\documentclass[11pt,a4paper,reqno]{amsart}
\usepackage[T1]{fontenc}
\usepackage{lmodern}
\usepackage{amsmath,amssymb,amsthm,booktabs}
\usepackage[a4paper,textwidth=151mm,textheight=235mm,centering,headsep=6mm]{geometry}
\usepackage{xcolor}
\definecolor{inkblue}{RGB}{24,61,103}
\usepackage[colorlinks=true,linkcolor=inkblue,citecolor=inkblue,urlcolor=inkblue,
  pdfauthor={Mikhail Gruznov},
  pdftitle={Pure threshold words and Ochem's exponential growth conjecture}]{hyperref}
\newtheorem{theorem}{Theorem}
\newtheorem{lemma}[theorem]{Lemma}
\newtheorem{corollary}[theorem]{Corollary}
\newtheorem{proposition}[theorem]{Proposition}
\theoremstyle{remark}
\newtheorem*{remark}{Remark}
\newcommand{\RT}{\operatorname{RT}}
\newcommand{\card}[1]{\lvert #1\rvert}
\newcommand{\evens}{\mathcal E}
\newcommand{\word}[1]{\mathtt{#1}}
\ifdefined\pdftrailerid\pdftrailerid{}\fi
\allowdisplaybreaks[1]

\title[Pure threshold words and Ochem's conjecture]{Pure threshold words and Ochem's\\ exponential growth conjecture}
\author{Mikhail Gruznov}
\address{Independent researcher, Tallinn, Estonia}
\date{16 December 2026}

\begin{document}
\begin{abstract}
For each even $n$ from $12$ to $26$ we construct exponentially many
words on $n$ letters in which no factor has exponent greater than
$n/(n-1)$ and every factor attaining this exponent has least period
$n-1$. Together with earlier results this proves Ochem's conjecture
that threshold languages grow exponentially over every alphabet of
size at least three. We assign four binary blocks to each of
27 letters. For every occurrence of a letter in a threshold word on
this alphabet we choose one of its four blocks independently. A single
Pansiot decoder reads the concatenation. We give a finite criterion
for this construction and verify it by computer. For each of the eight
alphabet sizes we obtain at least $2^{\ell/2500}$ such words of every
length $\ell\ge1$.
\end{abstract}
\maketitle

\section{Introduction}

The binary threshold words are precisely the overlap-free binary
words. Restivo and Salemi \cite[p.~198]{RestivoSalemi85} proved that
their number at length $\ell$ is bounded by a polynomial in $\ell$.
Ochem proved exponential growth for three
and four letters and conjectured it for every alphabet of size at least five
\cite[Conjecture~6.1]{Ochem05}, \cite[Conjecture~4.4]{Ochem06}.
We complete the proof of this conjecture.

Write $A_n=\{1,\ldots,n\}$. A factor is a contiguous subword. The
\emph{exponent} of a nonempty word is its length divided by its least
positive period. A word is $\beta^+$-free if all its nonempty factors
have exponent at most $\beta$. The \emph{repetition threshold}
$\RT(n)$ is the infimum of all $\beta$ for which there are arbitrarily
long $\beta^+$-free words over $A_n$. The threshold language $T_n$
consists of all finite $\RT(n)^+$-free words over $A_n$. Dejean's conjecture
\cite{Dejean72}, proved in stages and settled independently by Currie
and Rampersad \cite{CurrieRampersad11} and Rao \cite{Rao11}, gives
\[
  \RT(3)=7/4,\qquad \RT(4)=7/5,\qquad
  \RT(n)=n/(n-1)\quad(n\ge5).
\]
Following Tunev and Shur \cite[p.~801]{TunevShur12}, we call a word
in $T_n$, $n\ge5$, \emph{pure} if each factor of exponent $n/(n-1)$
has least period $n-1$. Such a factor has length $n$ and repeats just
its first letter. Write $U_n$ for the language of pure threshold words.

For a language $L$ write $C_L(\ell)$ for the number of its words of
length $\ell$. When $L$ is closed under factors and contains words of
all lengths, its growth rate is
\[
  \alpha(L)=\lim_{\ell\to\infty} C_L(\ell)^{1/\ell}
           =\inf_{\ell\ge1} C_L(\ell)^{1/\ell}.
\]
Indeed, splitting a word gives $C_L(i+j)\le C_L(i)C_L(j)$, so the
formula follows from subadditivity of $\log C_L$. We say that $L$
grows exponentially if $\alpha(L)>1$.

Our construction uses the same source alphabet of size 27 for all
eight target alphabets. Write $\evens=\{12,14,16,18,20,22,24,26\}$.
For $n\in\evens$, let $K_n$ be the corresponding block length in the list
\[
  2500,\quad2600,\quad3000,\quad3400,\quad
  3800,\quad4200,\quad4500,\quad5000.
\]

\begin{theorem}\label{thm:main}
For every $n\in\evens$ and every $m\ge1$ there is an explicit injection
\begin{equation}\label{eq:inject}
    (T_{27}\cap A_{27}^m)\times A_4^m
       \longrightarrow U_n\cap A_n^{K_nm}.
\end{equation}
Since $T_{27}$ contains words of every length \cite{CurrieRampersad09},
\eqref{eq:inject} implies that for every $\ell\ge1$,
\begin{align}
  C_{T_n}(\ell)&\ge C_{U_n}(\ell)\ge 4^{\ell/K_n}\ge 2^{\ell/2500},\label{eq:point}\\
  \alpha(T_n)&\ge\alpha(U_n)\ge
                     \bigl(4\alpha(T_{27})\bigr)^{1/K_n}.\label{eq:rate}
\end{align}
\end{theorem}

\begin{corollary}[Ochem's conjecture, {\cite[Conjecture~1]{CMR20}}]\label{cor:ochem}
For every $n\ge3$ the threshold language $T_n$ grows exponentially.
\end{corollary}
\begin{proof}
Ochem proved the cases $3,4$ \cite[Theorem~4.2]{Ochem06}, and
Kolpakov and Rao proved the cases $5$ through $10$ \cite{KolpakovRao11}.
For $11\le n\le26$, the odd cases follow from Tunev and Shur
\cite[Theorem~1]{TunevShur12} and the even cases
from Theorem~\ref{thm:main}. Nga Eloundou \cite[Theorem~4.6]{Nga26}
also covers $12,14,16,18,20$. Currie, Mol and Rampersad
\cite[Theorem~2]{CMR20} proved the result for every $n\ge27$.
\end{proof}

Tunev and Shur \cite[p.~801]{TunevShur12} proved exponential growth
of $U_n$ for odd $7\le n\le101$ (see also \cite[p.~14]{Gorbunova13})
and conjectured it for every $n\ge5$. Our Theorem~\ref{thm:main}
settles eight even cases of their Conjecture~1. Together these results
cover $11\le n\le27$. For $n\in\evens$ an infinite branch in the prefix
tree of $U_n$ gives an infinite word with all factors in $U_n$, as
conjectured for every $n\ge5$ by Badkobeh, Crochemore and Rao
\cite[Conjecture~5.4]{BCR14}.

\subsection*{Related work and method}
The exceptions listed in \cite[\S4]{CMR20} and
\cite[\S2.2.2]{Climenhaga26} form the set $\evens$. In her honours
thesis, Muriel Nga Eloundou \cite[Theorems~4.1 and~4.6]{Nga26} used
binary replacement rules to prove exponential growth of $T_n$ for
$5\le n\le21$. For $n=12,14,16,18,20$ her lower bounds for $T_n$
have exponential bases larger than $4^{1/K_n}$ \cite[Table~4.1]{Nga26}.
Searches for $22\le n\le26$ were then in progress \cite[p.~43]{Nga26}.
Our construction gives pure words for all eight sizes independently
of those computations.

The constructions of Brandenburg and Brinkhuis for ternary square-free
words allow a choice of two images at each occurrence of a letter
(see Berstel \cite[\S3.2]{Berstel05} and Grimm
\cite{Grimm01}). Ochem \cite[\S4]{Ochem06}
transferred growth from a larger alphabet. Tunev \cite[\S1.2]{Tunev13}
attributes a morphic descent criterion for threshold words to his
joint work with Shur \cite{TunevShur12}. In the conclusion of his 2011
thesis, included in the source archive of \cite{Tunev25}, Tunev
sketches a choice of three images per letter. His later constructions for even alphabets leave a
pair condition to be checked \cite[\S\S3.4 and~5.2]{Tunev25}.

We encode the source letters by binary blocks of equal length and
apply Pansiot decoding \cite{Pansiot84} as in Carpi \cite{Carpi07}
and Currie, Mol and Rampersad \cite[\S2]{CMR20}. Since a block can decode
differently depending on the preceding blocks, we trace a repetition
in the decoded word back to a match in the binary encoding. If the
match is long enough, its two copies start at the same offset within
their respective blocks, so we can compare the corresponding source letters.
Two blocks for the same letter may agree almost everywhere, but
at a given shift the exponent bound limits how long the two source
factors can agree. Only the ends of the match require estimates on
the binary blocks.

\section{Repetitions and decoding}\label{sec:decoder}

Positions start at zero. Write $w[i,j)$ for the factor from position $i$
up to, but excluding, position $j$. For $p,r\ge1$ we call
\begin{equation}\label{eq:match}
  w[t,t+r)=w[t+p,t+p+r), \qquad 0\le t,\quad t+p+r\le\card{w},
\end{equation}
a match of period $p$ and excess $r$. Equivalently, $p$ is a period of
the factor $w[t,t+p+r)$. The two copies may overlap.

Fix $n\ge5$ and put $h=n-1$. A word over $A_n$ lies in $T_n$ if and
only if every match satisfies $hr\le p$. It lies in $U_n$ if and only if
\begin{equation}\label{eq:clean}
  hr\ge p\quad\Longrightarrow\quad (p,r)=(h,1)
  \qquad\text{for every match.}
\end{equation}
Indeed, the least period of the factor in \eqref{eq:match} is at most
$p$, so its exponent is at least $1+r/p$. If $hr=p$, a smaller period
would give a strict violation. Conversely, testing all periods includes
testing the least period.

The decoder $\gamma_n$ starts with a queue $(n-1,n-2,\ldots,1)$
and a spare letter $n$. Remove the front letter and, if the input
bit is $1$, exchange it with the spare. Append the resulting letter
to the queue and emit it. Repeat for each bit without resetting
the state. For example, $\gamma_5(\word{0})=4$ and
$\gamma_5(\word{1})=5$, whereas $\gamma_5(\word{10})=53$.

Read the queue backwards and put the spare last. Starting from
$(1,\ldots,n)$, bits $0$ and $1$ rotate the first $h$ and $n$ entries,
respectively, one place to the right. This updates the inverse prefix
permutation for the cycles $(1\,\cdots\,h)$ and $(1\,\cdots\,n)$
acting on the right \cite[\S2]{CMR20}. The new first entry is the
emitted letter.

\begin{lemma}\label{lem:decode}
For a fixed initial state, decoding is injective and preserves prefixes.
Changing the initial state applies one permutation of $A_n$ to the
entire output. If $w=\gamma_n(x)$ has a match \eqref{eq:match}
with $r>h$, then
\begin{equation}\label{eq:loss}
  x[t+h,t+r)=x[t+p+h,t+p+r).
\end{equation}
\end{lemma}
\begin{proof}
At the first bit where two inputs differ, the two possible outputs
are distinct. An input prefix determines all outputs up to that point.
Any two states are related by a permutation of the letters, and each
update commutes with the permutation.

At position $i\ge h$ the front of the queue is $w_{i-h}$, so
$x_i=0$ if and only if $w_i=w_{i-h}$. For $t+h\le i<t+r$ the
match gives both $w_i=w_{i+p}$ and $w_{i-h}=w_{i+p-h}$. Hence
$x_i=x_{i+p}$ throughout this interval.
\end{proof}
\section{A descent criterion with several images per letter}\label{sec:descent}

Let $s\ge n+1$. For each letter $a\in A_s$ choose a nonempty family
$F_a$ of binary blocks of a common length $K\ge1$. Suppose the
families are pairwise disjoint, and let $\pi(B)=a$ for $B\in F_a$.
Call blocks $B,B'$ \emph{compatible} if $\pi(B)\ne\pi(B')$.
Only such blocks can be neighbours in the encoding of a word in $T_s$,
since equal adjacent letters would form a square.

Over all compatible pairs, let $a_0$ and $b_0$ be the maximum lengths
of a common prefix and a common suffix, respectively. Let $c_0$ be
the maximum length of an interval $[i,j)\subseteq[0,K)$ on which
$B[i,j)=B'[i,j)$ for some compatible pair $B,B'$. The offsets in
this comparison must agree. Put $L=\max\{a_0+b_0,c_0\}$.

\begin{theorem}[Descent]\label{thm:descent}
Let $n\ge5$, $s\ge n+1$, $h=n-1$ and let the families be as above.
Suppose the following hold for some integer $S\ge1$.
\begin{enumerate}
\item[\rm (i)] For every ordered compatible pair $B,B'$,
   $\gamma_n(BB')$ belongs to $U_n$.
\item[\rm (ii)] If equal length-$S$ factors occur in $BB'$ and $CC'$
   for compatible pairs $(B,B')$ and $(C,C')$, their starts are
   congruent modulo $K$. The pairs may coincide.
\item[\rm (iii)] With $D=S+h-1$, the block length $K$ satisfies
   \begin{equation}\label{eq:margins}
        K+1\ge nD,\qquad K>h(L+h).
   \end{equation}
\end{enumerate}
Given $u=u_0\cdots u_{m-1}\in T_s$, choose $B_j\in F_{u_j}$
independently at every position. Then
\[
           \gamma_n(B_0B_1\cdots B_{m-1})\in U_n .
\]
The output determines both $u$ and the entire sequence of choices.
\end{theorem}

\begin{proof}
Put $x=B_0\cdots B_{m-1}$ and $w=\gamma_n(x)$. The empty input
is immediate. Every interval of length at most $K+1$ meets at most
two successive blocks. Indeed, the starting offset is at
most $K-1$, and $(K-1)+(K+1)=2K$. An interval starting in the
last block can be covered by appending any compatible block. This
also deals with $m=1$. For an interval in $w$, Lemma~\ref{lem:decode}
allows us to decode the covering pair in isolation, since one
permutation acts on the entire pair.

Consider a match \eqref{eq:match} in $w$ with $hr\ge p$.
If $r\le D$, its span has length
\[
               p+r\le nr\le nD\le K+1.
\]
By (i) and \eqref{eq:clean}, the match has $(p,r)=(h,1)$, as required.

Now let $r>D$. By \eqref{eq:loss} the bits of $x$ on
\[
            I=[t+h,t+r)
\]
agree with those on $I+p$, and $\card I=r-h\ge S$. By
\eqref{eq:margins}, $S\le D\le nD\le K+1$, so the first $S$ bits
of each interval occur in a compatible pair. The two covering pairs
start at multiples of $K$.
Thus (ii) gives $p=Kq$ for some integer $q\ge1$.

The blocks meeting $I$ have consecutive indices. For each such
index $j$, the part in $I$ is compared with the same offsets in
$B_{j+q}$. Call $j$ \emph{matched} if $u_j=u_{j+q}$. Every block
strictly between the first and last blocks meeting $I$ lies entirely
in $I$, so $B_j=B_{j+q}$ and $j$ is matched. Only the first and
last indices can be unmatched. Hence the matched indices form a
possibly empty interval. Let $e$ be the number of matched indices.
If $e>0$, the source has a match of period $q$ and excess $e$.
Since $u\in T_s$,
\begin{equation}\label{eq:source}
                  q\ge (s-1)e\ge ne .
\end{equation}

Each matched index $j$ contributes at most $K$ bits to $I$, even when
$B_j\ne B_{j+q}$. If $I$ meets at least two
blocks, an unmatched first block contributes a common suffix of
compatible blocks, of length at most $b_0$. An unmatched last block
contributes a common prefix of length at most $a_0$. If $I$ meets
just one block and its index is unmatched, the comparison can be
internal to both blocks, and its length is at most $c_0$. In all
cases
\begin{equation}\label{eq:ends}
                     r-h\le eK+L.
\end{equation}
Using the strict inequality in \eqref{eq:margins}, we obtain
\[
            hr\le heK+h(L+h)< K(he+1)\le Kq=p.
\]
The last step uses $q\ge1$ for $e=0$ and \eqref{eq:source} for
$e\ge1$. This contradicts $hr\ge p$ and proves purity.

Finally, the initial decoder state is fixed, so $w$ determines $x$.
Cutting $x$ into blocks of length $K$ recovers the choices, and
applying $\pi$ recovers $u$.
\end{proof}

\begin{remark}\label{rem:gap}
The argument also gives a uniform gap below the threshold for matches
of excess at least two in the constructed words. Set $\delta=(L+h)/K$.
Then for $r\ge2$,
\[
   \frac{r}{p}\le
   \max\left\{\frac{D}{hD+1},\,\delta,\,
                    \frac{1+\delta}{s-1}\right\}<\frac1h .
\]
For $r\le D$, purity gives $p\ge hr+1$. For $r>D$,
the alignment argument and \eqref{eq:ends} apply to any match,
regardless of its exponent. They give $r/p\le(e+\delta)/q$.
Use $q\ge1$ if $e=0$ and \eqref{eq:source} otherwise. The strict
bound follows from $\delta<1/h$ and $s-1\ge h+1$.
\end{remark}
\section{The eight binary codes}\label{sec:codes}

We use $s=27$ and $S=128$ throughout. Each family consists of one
binary word from the ancillary data and three variants. Each variant
is obtained from the original word by a single transposition of
unequal adjacent bits near its centre. Two blocks for the same letter
therefore differ in at most four positions.

An original block and any of its variants have a common prefix and a
common suffix of total length $K-2$. Including such pairs in the
definition of $L$ would violate the second inequality in \eqref{eq:margins}.

\begin{proposition}\label{prop:finite}
For every $n\in\evens$ the families specified in the ancillary files
satisfy the hypotheses of Theorem~\ref{thm:descent} with the parameters
in Table~\ref{tab:codes}.
\end{proposition}

\begin{table}[htbp]
\caption{Parameters of the eight codes. Here $h=n-1$, $D=128+h-1$,
$L=\max\{a_0+b_0,c_0\}$, $u=K_n-nD+2$ and $v=K_n-h(L+h)$.}
\label{tab:codes}
\centering
\setlength{\tabcolsep}{9pt}
\begin{tabular}{@{}rrrrrrrr@{}}
\toprule
$n$ & $K_n$ & $a_0$ & $b_0$ & $c_0$ & $L$ & $u$ & $v$\\
\midrule
12 & 2500 & 67 & 65 & 67 & 132 &  846 &  927\\
14 & 2600 & 72 & 76 & 76 & 148 &  642 &  507\\
16 & 3000 & 77 & 69 & 77 & 146 &  730 &  585\\
18 & 3400 & 80 & 67 & 80 & 147 &  810 &  612\\
20 & 3800 & 82 & 68 & 82 & 150 &  882 &  589\\
22 & 4200 & 61 & 74 & 74 & 135 &  946 &  924\\
24 & 4500 & 66 & 59 & 66 & 125 &  902 & 1096\\
26 & 5000 & 73 & 66 & 73 & 139 & 1050 &  900\\
\bottomrule
\end{tabular}
\end{table}

\begin{proof}[Computer-assisted proof]
For each $n$ the corresponding file in \texttt{data/} contains a
header and 27 rows of length $K=K_n$. Row $i$, numbered from zero,
is the first block of $F_{i+1}$. The three records for $(n,i)$ in
\texttt{variants.tsv} specify the other blocks in order. Each record
gives a zero-based offset and the two bits before and after the swap.
For instance, the three variants of row 0 at $n=12$ swap the bits
starting at offsets 1245, 1256 and 1234, respectively.

The program \texttt{verify.cpp} checks the row lengths, the alphabet,
the edits and the distinctness of the 108 resulting blocks. It forms
all $27\cdot26\cdot 4^2=11\,232$ ordered compatible pairs at each size,
giving $89\,856$ pairs in total. The following tests are exhaustive.

\smallskip
\noindent\emph{Decoded pairs.}
For a pair $B,B'$ compute $w=\gamma_n(BB')$ with no reset at
the join. Start with the increasing list of all positions of $w$.
At depth $d$ a list consists of starts of equal length-$d$ factors.
Drop positions $i$ with $i+d=\card w$ and partition the others by
$w_{i+d}$, retaining their order. Each new list thus contains
precisely the occurrences of one factor of length $r=d+1$.
For consecutive starts in that list, check that the gap $p$ satisfies
$p\ge hr$ and record $p$ if equality holds. If these tests pass,
every nonconsecutive gap is strictly larger than $hr$. Lists of
size at most one need no further processing. This checks every
possible match in \eqref{eq:clean}, including overlapping matches.
There were no gaps smaller than $hr$. For each $n$ the set of
equality periods over all pairs was exactly $\{h\}$.

\smallskip
\noindent\emph{Binary synchronisation.}
For each $n$ the program uses a single dictionary across all
compatible pairs $B,B'$. As it scans the length-128 factors of
$BB'$ starting at $0,\ldots,2K-128$, it records the starting
position of each new factor modulo $K$ and checks every later
occurrence against that residue. The program resolves hash collisions
by comparing all 128 bits. No factor occurred at two different
residues.

\smallskip
\noindent\emph{Lengths.}
For each compatible pair the program compares the blocks bit by bit.
Table~\ref{tab:codes} gives the maximum lengths $a_0,b_0,c_0$ of the
initial, final and longest runs of agreement, respectively. Both $u$
and $v$ are positive in every row, so \eqref{eq:margins} holds.
\end{proof}

For $n=26$ and one matched index, the smallest shift allowed by
\eqref{eq:source} is $q=26$. Even if all $5000$ bits of the matched
block agree, \eqref{eq:ends} gives
\[
  25r\le 25(5000+139+25)=129100<130000=26K .
\]

Synchronisation must be checked again after adding the alternatives.
At $n=14$ the original block in row 6 and the first variant of row 5
have equal length-92 factors at offsets 50 and 1288, respectively.
Thus the enlarged collection fails condition~(ii) at $S=92$.
The same window test on the 27 original blocks alone succeeds
even at $S=88$.

\subsection*{Reproduction}
To verify Proposition~\ref{prop:finite} with a C++17 compiler, run
the following commands in the directory containing \texttt{verify.cpp}.
\begin{verbatim}
c++ -O3 -std=c++17 verify.cpp -o verify
./verify data variants.tsv
\end{verbatim}
The program prints the eight rows and ends with
\texttt{PASS (89856 pairs)}. A second implementation,
\texttt{crosscheck.cpp}, decodes by rotating the inverse permutation
and sorts exact 128-bit keys. It checks that every edit preserves
the first and last 127 bits. For a fixed ordered pair of letters, all
sixteen choices therefore give the same windows across the join.

The second program checks that equal letters are at least $h$
positions apart and that equal digrams start more than $2h$
positions apart. For a distance $p>2h$
a violation requires a match of length $\lceil p/h\rceil\ge3$.
The program therefore examines previous occurrences of the same
trigram and tests whether the match reaches this length. The two
implementations agreed on all eight sizes. The ancillary files
include negative controls and a program to reconstruct the edits.
Starting at the centre of each original block, \texttt{find.cpp}
tries adjacent transpositions at increasing distances and tests for
repetitions near the edit and at joins with other original blocks.
These filters only select candidates. The proof uses the supplied
blocks and edits directly and requires no search.

\section{Counting the images}\label{sec:count}

\begin{proof}[Proof of Theorem~\ref{thm:main}]
Fix $n\in\evens$ and set $K=K_n$. Proposition~\ref{prop:finite}
and Theorem~\ref{thm:descent} give \eqref{eq:inject} when
the four blocks of each family are indexed by $A_4$. Each occurrence
of a source letter admits all four choices independently. Thus
\begin{equation}\label{eq:count}
           C_{U_n}(Km)\ge 4^m C_{T_{27}}(m).
\end{equation}
By the theorem of Currie and Rampersad \cite{CurrieRampersad09},
$C_{T_{27}}(m)\ge1$ for every $m$. Split each word of length $K\ell$
in $U_n$ into $K$ pieces of length $\ell$. Since $U_n$ is closed
under factors, all $K$ pieces belong to $U_n$. Hence
\[
        C_{U_n}(\ell)^K\ge C_{U_n}(K\ell)\ge 4^\ell .
\]
Since $K\le5000$, we have $4^{\ell/K}\ge 2^{\ell/2500}$. This proves
\eqref{eq:point} for every length. Taking $(Km)$th roots in
\eqref{eq:count} and letting $m\to\infty$ gives \eqref{eq:rate},
since the limit defining $\alpha(U_n)$ is the same along multiples
of $K$. The other inequalities follow from $U_n\subseteq T_n$.
\end{proof}

The proof of \eqref{eq:point} needs only one source word of each
length. Fix an infinite $(27/26)^+$-free word over $A_{27}$. Each
infinite sequence of choices over $A_4$ then gives an infinite pure
word over $A_n$. Truncating the output at any block boundary gives
a word in $U_n$, so all finite prefixes lie in $U_n$. If two sequences
first differ at position $j$, their outputs differ by the end of
block $j$.

\subsection*{Further questions}
Can the same criterion prove exponential growth of $U_n$ for every
sufficiently large even $n$? For $n=28$, it would suffice to find
29 pairwise disjoint two-element families of blocks that together
satisfy the hypotheses of Theorem~\ref{thm:descent}. More generally, if each
family has $b$ members, the same count
gives $\alpha(U_n)\ge (b\alpha(T_s))^{1/K}$. For fixed $n$ and $s$,
how large can $\log(b)/K$ be under the hypotheses of
Theorem~\ref{thm:descent}?

\subsection*{Use of AI systems}
The author selected the research goals, coordinated the model-assisted
workflow and decided which directions to pursue. OpenAI's ChatGPT and
Anthropic's Claude were used extensively in this work. The models
proposed the construction and arguments for the proofs. They wrote
search and verification programs, checked the proofs and computations,
and drafted and revised the manuscript. The author takes responsibility
for the statements, proofs and accompanying files.

\bibliographystyle{plain}
\bibliography{references}
\end{document}